\documentclass[trackchanges]{aastex701}
\usepackage{graphicx, amsmath, amssymb, float, comment, bm, hyperref, xcolor, natbib, tabularx, array, booktabs}

\DeclareMathOperator{\E}{\mathbb{E}}

\begin{document}

\title{Prospects of Detection of Strongly Lensed Gravitational Wave Sources with International Gravitational Wave Observatory Network of Five Detectors}

\author[0009-0004-4937-4633]{Aniruddha Chakraborty}
\affiliation{Tata Institute of Fundamental Research, 
Homi Bhabha Road, Navy Nagar, Colaba, 
Mumbai 400005, India}
\email{aniruddha.chakraborty@tifr.res.in}

\author[0000-0002-3373-5236]{Suvodip Mukherjee}
\affiliation{Tata Institute of Fundamental Research, 
Homi Bhabha Road, Navy Nagar, Colaba, 
Mumbai 400005, India}
\email{suvodip@tifr.res.in}

\begin{abstract}
Gravitational lensing of gravitational waves (GWs) in the geometric-optics regime produces multiple images of a source with same source properties, but with different magnifications, phase-shifts, and lensing time-delays. This work aims to assess the feasibility of the detection of strongly lensed GWs from future observations with GW detectors, such as LIGO, Virgo, KAGRA, and LIGO-India. Starting from a realistic simulation of GW sources embedded in a cosmological simulation \texttt{MICECATv2.0}, and considering the singular isothermal sphere lens model, we calculate the probability of detecting lensed events with the aforesaid GW detectors. As distant sources are more likely to be lensed, we find that about 60\% of these sources have at least one lensed image with a matched-filtering signal-to-noise ratio in super-threshold (above eight) to qualify as an event and the other image of the lensed pair is sub-threshold, while for the remaining 40\% of the simulated lensed events, both the lensed images are sub-threshold. Furthermore, to assure confirm detection of strongly lensed images from the same source and not from different sources whose properties match and that are also within the sky-localization error, we estimate the astrophysical false alarm rate for the detection of strongly lensed events. We find that with a network of five detectors and the currently known merger rate of binary black holes, strongly lensed events having a lensing time-delay less than six days can be isolated from astrophysical background more confidently than otherwise, as astrophysical sources can produce a large false alarm for longer time-delays.

\end{abstract}


\section{Introduction}
Gravitational wave (GW) radiation occurs when an astrophysical system undergoes time-varying changes in the quadrupolar moment of its mass as described in the general relativity \citep{Einstein:1915ca, PhysRev.117.306, Cutler:1994ys}. Although there are several ways of producing GWs, compact binary coalescence (CBC) is the best modelled one among these \citep{Maggiore:1999vm, Hughes:2009iq, Spera:2022byb, Chatziioannou:2024hju}. As a consequence, the ground-based LIGO-Virgo-KAGRA (LVK) collaboration has detected more than 300 CBC sources of GWs over the last decade \citep{LIGOScientific:2018mvr, LIGOScientific:2020ibl, LIGOScientific:2021usb, KAGRA:2021vkt, LIGOScientific:2025slb, LIGOScientific:2026wfs}. 
 
Another physical phenomena described in the general relativity is gravitational lensing. When a massive object sits close to the line-of-sight of a GW source, the GW radiation undergoes spatial and temporal level distortions, known as gravitational lensing \citep{1992grle.book.....S, Bartelmann:2010fz}. Lensing can amplify the GWs in chromatic and achromatic ways in the wave-optics and geometric-optics regimes, respectively \citep{Takahashi:2003ix}. However, in both these regimes, no lensed GW detection has been confirmed by the LVK collaboration \citep{LIGOScientific:2023bwz, LIGOScientific:2025cwb}. However, there is one interesting lensed GW candidate, GW231123 \citep{LIGOScientific:2025rsn}, which was hypothesized to be lensed due to its observed heavy masses \citep{Goyal:2025eqo, 5292-948q}, while several other works disfavour its lensing or remain inconclusive \citep{Chakraborty:2026yci, Cheung:2026pky, Shan:2025dcd} as the GW event is heavily impacted by waveform systematics. Previous works estimate that the detectable lensing rate is $0.1-0.6\%$ \citep{Chen:2003uu, LIGOScientific:2023bwz}. Therefore, a lensed GW is bound to be detected in the future with a couple of thousand GW detections \citep{Oguri:2018muv, Urrutia:2021qak, Robertson:2020mfh}.

In the next major observation run of IGWN, in the design sensitivity \citep{KAGRA:2013rdx}, there would be a significant improvement in the detector sensitivities, making a significant fraction of increase in the observable volume of the universe \citep{LIGO_O5}. The probability of gravitational lensing depends on the presence of intervening matter between the source and the observer \citep{Oguri:2018muv, Urrutia:2021qak, Robertson:2020mfh}. Therefore, distant sources, with more intervening matter, are more likely to be lensed. As a consequence, future observations, with the increase in observation reach of cosmic volume, has a higher probability of detecting a lensed GW.

This work focuses on the detectability of lensed GWs from the O5 observational run with the network of five GW detectors: LIGO-Hanford (H1) \citep{PhysRevLett.123.231107, PhysRevD.93.112004, PhysRevLett.116.131103, Harry:2010zz, KAGRA:2013rdx}, LIGO-Livingston (L1) \citep{KAGRA:2013rdx, LIGOScientific:2014pky, PhysRevD.111.062002, LIGO:2024kkz, PhysRevD.102.062003}, Virgo (V1) \citep{VIRGO:2014yos, PhysRevLett.123.231108, Virgo:2022ysc, Luck:2010rt, 2014CQGra..31v4002A, Dooley:2015fpa}, KAGRA (K1) \citep{KAGRA:2020tym, PhysRevD.88.043007, Somiya:2011np}, and the upcoming LIGO-India (A1) \citep{Saleem:2021iwi, LIGO_India}. The simulation of sources and lenses are performed as follows. We simulate GW sources using the observed population of GW sources with the help of \texttt{GWSIM} \citep{Karathanasis:2022hrb}. Galaxy lenses are obtained from the simulated catalog of \texttt{MICECAT-v2} \citep{Crocce:2013vda}. We do lensing of the GW sources using the galaxy lenses and find the sources that produce pair of magnified-demagnified images. We find the visibility of the individual sources with a matched-filter search. To detect an event pair as lensed, we deploy two stages of searches to remove the noise contamination and the astrophysical contamination respectively. This search for the lensed GW sources is made with the model-independent cross-correlation tool \texttt{GLANCE} \citep{Chakraborty:2024net}. We find the detectability of the lensed GW pairs and discuss about the feasibility of any future lensing detection.

\begin{figure}
    \centering
    \includegraphics[width=0.8\linewidth]{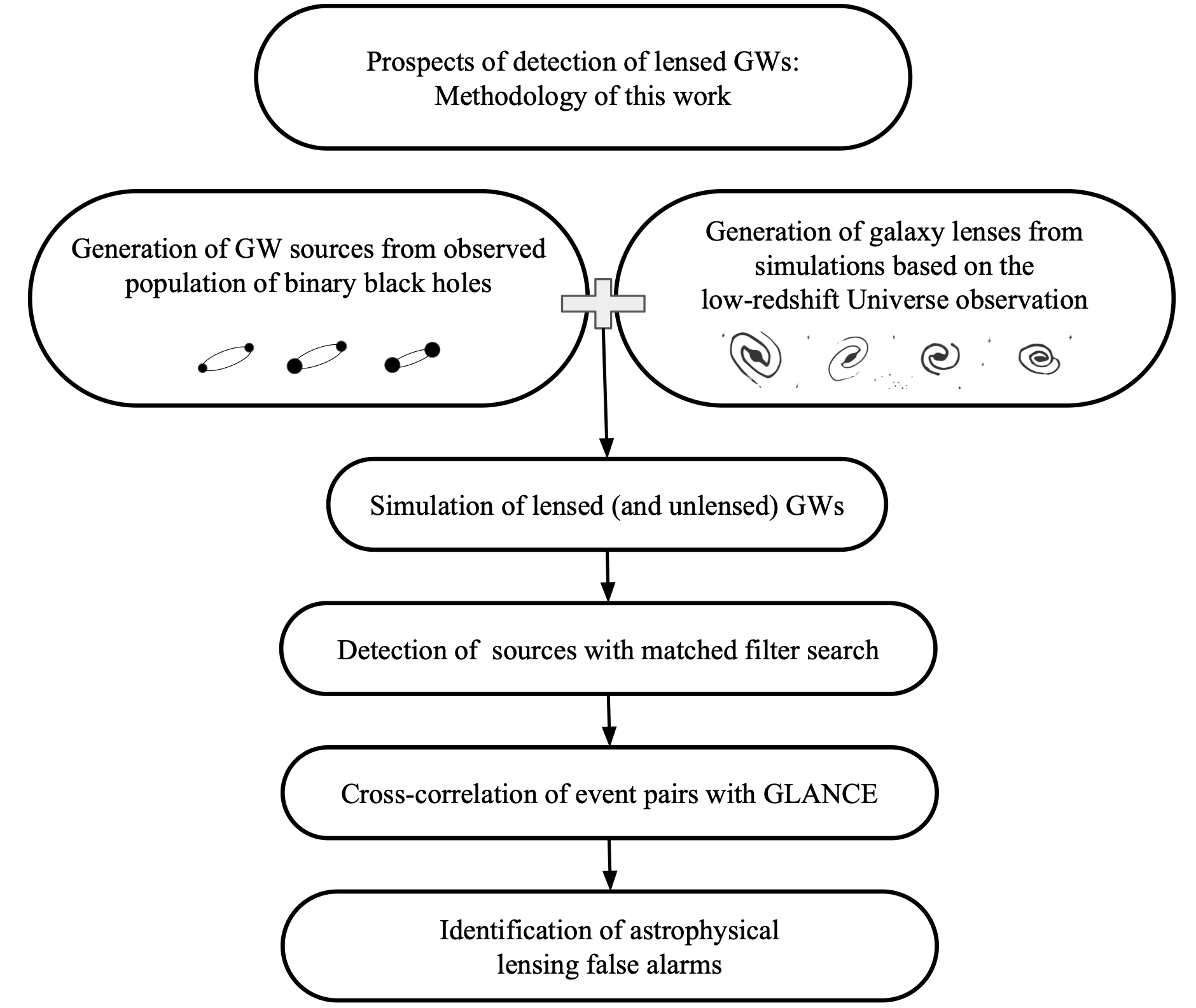}
    \caption{In this diagram, we describe the outline of this work, intending to find whether a lensing detection can be made possible with an upgraded ground-based GW detector network. We simulate GW sources and galaxy lenses. We then do lensing of GW sources assuming an SIS halo of dark matter. The search of GW sources is performed using matched-filtering searches, which leads us to super-threshold and sub-threshold signals. We search for lensing among the GW signals using the strain-level cross-correlation method GLANCE.}
    \label{fig:overview_project}
\end{figure}

The work has been divided into the sections as follows. In section \ref{sec:lensing_of_gw}, we discuss how GWs are modified in the geometric optics lensing. In section \ref{sec:glance}, we describe the framework behind the cross-correlation-based lensing finder \texttt{GLANCE}. In section \ref{sec:simulation}, we discuss the method behind the generation of synthetic GW sources and galaxy lenses and the implementation of lensing of GW sources. In section \ref{sec:results}, we first eliminate the false lensing alarms from noise and then identify the false lensing alarms coming from astrophysical yet unlensed GW sources. We find the detection criteria of the lensed GW sources. This helps us constrain the region of the parameter space where a future lensing detection can be made without any confusion from astrophysical contaminants. Finally, this brings us to the conclusion and future prospects in the section \ref{sec:conclusion}. The workflow, followed here, is presented schematically in the figure \ref{fig:overview_project}.

\section{Lensing of Gravitational Waves} \label{sec:lensing_of_gw}

In the theory of general relativity, the presence of matter or energy density creates a curvature in the otherwise flat spacetime. GWs, otherwise propagating in a straight path, curl around any massive object. This is known as gravitational lensing of GWs, creating spatial and temporal modifications to the GWs \citep{1992grle.book.....S, Bartelmann:2010fz}. In the wave-optics regime, these deflected GWs can interfere, producing frequency-dependent effects \citep{Takahashi:2003ix}. These interference effects due to lensing can be understood with the help of the Kirchhoff diffraction integral, widely used for EM wave diffraction studies. The characteristics of a lensed GW depend on several factors: (i) the wavelength of the GW signal, (ii) the gravitational potential of the lens, and (iii) the misalignment of the lens from the line-of-sight connecting the GW source and the observer. The propagation of GWs under the influence of a lensing object is governed by the following differential equation \citep{Takahashi:2003ix},
\begin{eqnarray}
  \left(\nabla^2 + \frac{\omega^2}{c^2} \right) \tilde{\phi} (\vec{r}, \omega) = \frac{4\omega^2 U(\vec{r})}{c^4} \tilde{\phi}(\vec{r}, \omega),
\end{eqnarray}
where $\nabla^2$ is the 3-dimensional Laplacian operator, $\omega$ is the angular frequency of the GW, $U(\vec{r})$ is the gravitational potential of the lens. Here, the GW is represented in the frequency domain, given by $h_{\mu \nu } (\omega, \vec{r}) = e_{\mu \nu} \tilde{\phi}(\omega, \vec{r})$ where $ \tilde{\phi}(\omega, \vec{r})$ consists of the amplitude and phase of the GW and $e_{\mu \nu}$ is its polarization. Note that, when no lens is present, i.e., $U(\vec{r}) = 0$, we obtain the familiar differential equation of free propagation of a wave.

The amplification factor is defined as the ratio of the lensed wave amplitude to the unlensed wave amplitude at a given frequency. It is given by, $A(f) = \frac{\tilde{\phi}^{\rm lensed}(\vec{r}, f)}{\tilde{\phi}^{\rm unlensed} (\vec{r}, f)}$. When the wavelength ($\lambda_{GW}$) is smaller/larger than the Schwarzschild radius ($R_s$) of the lens, it leads to the geometric-optics/wave-optics lensing regime, respectively. The term $\tilde{\phi}^{\rm lensed} (f, \vec{r})$ in the numerator of the amplification factor depends on the time-delay between the arrival of GWs through different spatial trajectories. This time-delay includes the geometric time-delay between GWs travelling from different deflected trajectories and the Shapiro time-delay, caused by the slowing of time near strong gravity \citep{1992grle.book.....S}. The total time-delay is given by,
\begin{equation}
    t_d(\vec{x}, \vec{y})=\dfrac{D_s \xi_0^2}{c D_l D_{ls}}\left(1+z_l\right)\left[\frac{1}{2}|\vec{x}-\vec{y}|^2-\psi(\vec{x})+\Phi_m(\vec{y})\right] \quad,
    \label{eq:td}
\end{equation}
where $z_l$ is the redshift of the lens, $c$ is the speed of light in vacuum. The first term provides the geometric time-delay, the second term provides the Shapiro time-delay\citep{PhysRevLett.13.789} and the third term is a choice to set the minimum time-delay $t_{d, \rm min}(\vec{x}, \vec{y})$ to zero\footnote{Here $\psi(\vec{x})$ provides the lens-plane potential of the gravitational lens. Let $D_l$ be the distance between the observer and the lens, $D_s$ be the distance between the observer and the source, and $D_{ls}$ be the distance between the lens and the source. Here, the term `distance' refers to the angular-diameter distance. The angular-diameter distance is a cosmological distance calculated from the measured/inferred angular size of/between objects. We use two dimensionless vectors $\vec{x}$ (in the lens plane) and $\vec{y}$ (in the source plane) as follows, $\vec{x} = \frac{\vec{\xi} } {\xi_0} \quad \text{and} \quad \vec{y} = \frac{ D_{l} \vec{\eta}}{\xi_0 D_s}$. Here, $\vec{\xi}$ is the impact parameter of an incoming ray in the lens plane, and $\xi_0$ sets the characteristic distance scale of the lens system. Here, $\vec{\eta}$ is the position of the source in the source plane. The origin of the lens plane is chosen in the centre of the lens. The origin of the source plane is chosen at the point where the optical axis (optical axis refers to the straight line joining the observer and the lens) intersects the source plane.}. Note that the expression of the time delay was written only in terms of the source plane quantities and lens plane quantities. This approximation, called the thin-lens approximation, is valid when the size of the lens is much shorter than the total distance covered by the GW. In this approximation, the deflection of the GW due to lensing occurs only at the lens plane. 

The amplification of the lensed GWs can be found using the Kirchoff integral as follows, 
\begin{equation}
    A(f)=\frac{D_s \xi_0^2}{c D_l D_{ls}} \frac{f}{i} \int d^2 \vec{x} \exp \left[2 \pi i f t_d(\vec{x}, \vec{y})\right], 
\end{equation}
where due to the expansion of the universe, a factor of $(1+z_l)$ sits with the frequencies $f$'s. The integral describes the addition of the GW phases shifted by geometric and Shapiro time-delays, across the lens plane. This phase-shifted GWs produce distinct interference pattern in the observer plane, depending on the frequency of the GW. An optical analogue is the observed intensity pattern from the two-slit interference experiment.

The lensing of a GW source in different regimes can also be described by a dimensionless parameter, $w$, that can be understood in terms of the ratio of the Schwarzschild radius of the lens and the wavelength of the GW. It is given by $ w \propto \frac {R_s}{\lambda}$ and $w \gg 1$, we are in the geometric optics lensing regime \citep{Takahashi:2003ix}. Both the modulus of the complex amplification factor $|A(f)|$ and its phase $\theta_A (f)$ converge to a value independent of the frequency of the GWs. The geometric optics amplification factor for any lens can be generalized as follows, 
\begin{equation}
F(f)=\sum_j\left|\mu_j\right|^{1 / 2} \exp \left[2 \pi i f t_{d, j}-i \pi n_j\right],
\end{equation}
where, the flux-magnification of the j-th image is $\mu_j = 1 / \operatorname{det}\left(\frac{\partial \vec{y}}{\partial \vec{x}_j}\right)$, and $t_{d,j} = t_d (\vec{x_j}, \vec{y})$ and $n = 0, 1/2, 1$ for the minimum, saddle point, maximum of the $t_d(\vec{x}, \vec{y})$ function, known as type-I, type-II and type-III images, respectively. We can write the lensed GW in the time domain as, 

\begin{equation}\label{eq:sl_amp}
\phi^{ \rm lensed} (t, \vec{r})=\sum_j\left|\mu_j\right|^{1 / 2} \phi^ {\rm unlensed}\left(t-t_{d, j}, \vec{r}\right) \exp \left[-i \pi n_j\right] .
\end{equation}

Therefore, in the geometric optics lensing regime, an image GW is magnified at its amplitude by a factor of $\sqrt{\mu_j}$, its arrival is delayed by time $t_{d, j}$, and its phase is shifted by the $n_j \pi$ radians. Thus, different lensed GW images are shifted in time and phase and are magnified differently, without altering any other property of the GWs. As a result, these GW images have identical amplitude evolution, frequency evolution, and phase evolution \citep{Dai:2017huk, Ezquiaga:2020gdt}. 

\section{Method of Detecting Lensed Gravitational Waves with \texttt{GLANCE}} \label{sec:glance}

Since geometric-optics lensed GW images are not modified at the wave morphology-level, the coherent use of the phase information of GWs can be used to look for lensed GWs. This is exactly what \texttt{GLANCE} \citep{Chakraborty:2024net} does. It performs strain-level cross-correlation between the GW events to look for identical GW morphologies. It does not rely on any astrophysical lens models for its operation of detecting lensed GW counterparts. The key idea is to find the similarity between time-domain strain data segments and quantify the correlation strength as compared to noise correlations \citep{Chakraborty:2024net}.

To find the similarity between two timeseries data, we calculate the cross-correlation defined by the following quantity,
\begin{equation}\label{eq:cc}
    a \otimes b = \frac{\langle a| b \rangle}{\sqrt{\langle a| a \rangle \langle b| b \rangle}} \hspace{0.25cm},
\end{equation}
where the inner product $\langle a| b \rangle$ for two time-series data is defined as:
\begin{equation}\label{eq:innerpdt}
    \langle a| b \rangle (t; t_d) = \frac{1}{\tau}\int _{t-\tau/2} ^{t+\tau/2}  a(t') b(t' + t_d)dt' \hspace{0.25cm},
\end{equation}
where $\tau$ is defined as the cross-correlation timescale. The cross-correlation being a normalized quantity, it ranges between $-1$ and $+1$. In reality, the data are not a continuous variable of time; they are sampled at specific time instances, and the above Eq. \ref{eq:innerpdt} can be obtained as,

\begin{equation}\label{eq:discreetinnerpdt}
    \langle a| b \rangle (t_i; t_d) = \frac{1}{N}\sum_{t' =t_i-t_{i-N/2}}^{t' =t_i + t_{i+N/2}}a(t')b(t'+t_d),
\end{equation}
where, we use $dt' = \tau/N $. In general, we can describe any two time-series data $d(t)$ to consist of two components: signal, $s(t)$ and noise, $n(t)$ as, 
\begin{equation}
    d(t) = s(t) + n(t) \hspace{0.25cm}.
\end{equation}
The cross-correlation between two data-segments $d_1(t)$ and $d_2(t)$ is given by,
\begin{equation}
    d_1 \otimes d_2 = \frac{\langle s_1 + n_1| s_2 + n_2 \rangle}{\sqrt{\langle s_1 + n_1| s_1 + n_1 \rangle \langle s_2 + n_2| s_2 + n_2 \rangle}}  \hspace{0.25cm}.
\end{equation}
Given that the cross-correlation is the norm-weighted mean of the time-series segments, we can use the relations of expectation values as follows

\begin{eqnarray}
    a \otimes b \propto& \langle a | b \rangle \hspace{0.25cm}\text{(up to normalization)}, \nonumber \\
    =& \E [a \cdot b], \nonumber \\
    =& \rm{Cov}(a, b) + \E[a]\E[b].
\end{eqnarray}

For uncorrelated signals, we can show that $\E [a \cdot b] =\E[a]\E[b]$. For noise segments with a mean of zero, we have $\E[n_1] = 0$ and $\E[n_2] = 0$. Therefore, when the noise segments are independent, $n_1 \otimes n_2 \propto \E[n_1 \cdot n_2] = \E[n_1] \E[n_2] \rightarrow 0$ is the same as $\tau \rightarrow \infty$. From similar arguments, as the signal and noise are independent, we can write, $s_1 \otimes n_2 \propto \E[s_1 \cdot n_2] = \E[s_1] \E[n_2] \rightarrow 0$ and $s_2 \otimes n_1 \rightarrow 0$. Two signals $s_1$ and $s_2$, if they have a similar phase and frequency evolution, are correlated in nature. This results in $\rm{Cov} (s_1, s_2) \neq 0 $, although the signals individually can have a mean of zero: $\E[s_1] = 0, \E[s_2] = 0$. Therefore, the cross-correlation between two similar signals is non-zero. 

However, if the signals are independent and uncorrelated, we have $\rm{Cov} (s_1, s_2) = 0$. Therefore, in the absence of noise, we can write that
\begin{equation}
d_1 \otimes d_2 =
\begin{cases}
= 1, & \text{for signals with same morphology, when correlation lag = their arrival time difference}, \\
< 1, & \text{else}.
\end{cases}
\end{equation}

In the case where there is no noise, for two lensed signals, when the lag between the data segments $t_d$ is equal to the lensing time-delay, we have $ d_1 \otimes d_2 = 1$, where $d_1, d_2$ denote the data segments of the lensed counterparts. With the presence of uncorrelated noise, it will result in a $ d_1 \otimes d_2 \neq 1$. For the same argument, two uncorrelated signals should cross-correlate to zero under no noise. However, the presence of noise makes it deviate from zero. Thus, to find out which signals are correlated from a statistical point of view, we need to quantify how strongly the two data segments are correlated as compared to uncorrelated noise cross-correlations. This is measured in terms of a cross-correlation signal-to-noise ratio (SNR), defined as,
\begin{equation}
    \rho_{cc}(t; t_d) = \frac{D_{12}(t; t_d) - \mu_{12}}{\sigma_{12}} \hspace{0.25cm},
\end{equation}
where, the cross-correlation on the data $D_{12}(t) = d_1(t) \otimes d_2 (t+ t_d)$. $\mu_{12}$ and $\sigma_{12}$ are the mean and the standard deviation of the cross-correlations performed between the segments where no signal is found, i.e., the noise segments $n_1(t') \otimes n_2(t' + t_d')$.

We use this method to distinguish correlated GW strains and find the degree of their overlap as compared to noise. If the two considered strain segments are uncorrelated, their cross-correlation SNR is lower than when the two have a common feature. This is how we can remove the uncorrelated noise artifacts and search for similar strain features for lensed GW signals.

\subsection{Brief discussion on noise false alarms and astrophysical false alarms in lensing detection}

As observed in the previous section that geometric-optics lensing keeps the wave morphology identical to an unlensed one, apart from three achromatic modifications: in its arrival time, in its phase, and in its amplitude \citep{1992grle.book.....S}, two lensed sources share similar GW strains. Thus, cross-correlation between lensed GWs in an optimal way in phase can be used for the detection of lensed GWs. This detection mechanism, called \texttt{GLANCE} \citep{Chakraborty:2024net}, is used for the detection of lensed GW counterparts. These lensed events are faint and often are buried under the detector noise. Therefore, to suppress the uncorrelated detector noise while picking up the common features, we develop a cross-correlation based method \texttt{GLANCE}. It finds the overlap between the strains of two GW events, and quantifies the strength of the cross-correlation signal above noise.

In the wave-optics regime, however, image multiplets are not not observed but these exists a single distorted image with frequency-dependent modulations. To search for such images, we carried out a residual cross-correlation based search on the GWTC-3\citep{Chakraborty:2025maj} and GWTC-4 \citep{Chakraborty:2025pxt} data with \texttt{$\mu$-GLANCE}\citep{Chakraborty:2024mbr}. The method finds the strength of residual cross-correlation across the detector network and finds the deviation from noise similar to \texttt{GLANCE}. 

In the above paragraphs, we discussed about mitigating noise to search for lensing. However, there is another class of contaminations that require attention: false lensing inference of unlensed astrophysical sources. This can be understood as follows. Two lensed GWs have similar signal pattern, however, the reverse is not true. Two similar signal patterns do not imply it is necessarily a lensed events. Sources that are unlensed, yet share similar characteristics, can arise from the population of GW sources\footnote{Unlike lensing of electromagnetic signal, where additional information of lensed properties and nearly negligible sky localization error, helps in reducing this false alarm}. Such event pairs can mimic GW lensing-like scenario, i.e., repetition of GW events with nearly same source properties. The confusion in detecting a true lensed event pair is characterized by a false alarm probability of lensing \citep{PhysRevD.107.063023, Keitel:2024brp, Chakraborty:2025lmk}. The lower the false alarm probability of the lensing detection, the higher the confidence in the claim. The population of unlensed CBCs can produce sources with similar source properties given a certain timescale, and such sources can be falsely classified as lensed \citep{Chakraborty:2025lmk}. Therefore, the characterization of lensing alarm rate is required before the claim of a lensing detection. While \texttt{GLANCE} calculates the overlap of two signals and removes noise contamination, astrophysical contaminants for lensing need a different treatment. We achieve this with the help of the information of the time-difference between the arrival of a pair of GW events. How the arrival-time difference information is used to classify false lensing alarms and to detect lensing is discussed in the later sections. 

% Since the lensed GW sources are expected to be observed from the same sky-patch, in the lensing search, we rule out event pairs that do not belong from the same sky-localization error. However, in this regard, there are also challenges from the detector network available for an observation. At least three detectors are required to be online during the observation of these lensed GW events, to triangulate the GW source and find the source position in the sky.

In the next section \ref{sec:simulation}, we discuss the simulation setup used in this analysis. We first generate a realistic population of GW sources. We obtain galaxy lenses from the MICECAT catalog. We simulate lensing of the GW sources with those lenses, to find the lensed GW sources and the magnification and time-delay of the images.

\begin{table}[ht]
\centering
\renewcommand{\arraystretch}{1.3}
\setlength{\tabcolsep}{10pt}
\begin{tabular}{|l|l|}
\hline
\textbf{Parameter Description} & \textbf{Value} \\
\hline
Mass distribution for the primary mass ($m_1$), and the secondary mass ($m_2$) of BBH & Power-law + Gaussian, Power-law \\ \hline
Exponent for the primary mass distribution law $m_1^{-\alpha}$, $(\alpha)$ & 3.4 \\ \hline
Exponent for the secondary mass distribution, law $m_2^{\beta}$, $(\beta)$ & 0.8 \\ \hline
Maximum primary/secondary mass, ($\rm M_{max}$ in solar mass) & 200 \\ \hline
Minimum primary/secondary mass, ($\rm M_{min}$ in solar mass) & 5 \\ \hline
Mean of the Gaussian peak for the primary mass distribution, ($\mu$) & 35 \\ \hline
Standard deviation of the Gaussian peak for the primary mass distribution, ($\sigma$) & 10.0 \\ \hline
Weight of the Gaussian in the total distribution, ($\lambda$) & 0.1 \\ \hline
Smoothing parameter for the mass distribution, $(\delta)$ & 4.8 \\ \hline
Spin alignment model & Random orientation $\theta_{1,2} \in [0, \pi]$ \\ \hline
Spin distribution model & Uniform $\chi_{\rm 1,2} \in\mathcal{U}[-1,1]$ \\ \hline
Redshift evolution model for the merger rate & Madau-Dickinson \\ \hline
Merger rate evolution parameter I $(m_{\alpha})$ for Madau model & 2.7 \\ \hline
Merger rate evolution parameter II $(m_{\beta})$ for Madau model & 2.9 \\ \hline
Peak merger rate redshift $(z_p)$ for Madau model & 1.9 \\ \hline
Merger rate in $\rm{Gpc}^{-3}.\rm{year}^{-1}$ at $z=0$ $(R_0)$ & 25 \\ \hline
Progenitor to BBH merger time delay model & $P(t_d) \propto t_d^{-1}$ \\ \hline
Progenitor to BBH merger time delay minimum value & 50 Myr \\ \hline
\end{tabular}

\caption{The table summarises the merging BBH models and the associated parameters used for the generation of GW sources.}
\label{tab:bbh_params_models}
\end{table}

\section{Methodology} \label{sec:simulation}
To generate the population of merging BBHs, we first assume a cosmology model for the universe. Here, the universe is chosen to be flat, $\Lambda CDM$, with Hubble constant $H_0 = 70$  km.s$^{-1}\rm .Mpc^{-1}$, dark energy and matter content of the universe to be $\Omega_{\Lambda} = 0.7$ and $\Omega_m =0.3$ respectively. 

We generate mock GW events with \texttt{GWSIM} \citep{Karathanasis:2022hrb} that are detectable by observatories H1, L1, V1, K1 and A1 over 10 years of observation period with O5 noise characteristics. To find the number of GW sources and their source properties, we use the rate equation with the source models described below.

\begin{equation}\label{eq:rate}
    N = T_{obs}\int _0 ^ z \frac{dV_c}{dz} \frac{R(z)}{1+z} \int P(\vec{\theta}) d{\vec{\theta}}. 
\end{equation}

In the following subsection \ref{sec:gen_gw}, we describe the terms in the above equation and their significances in details.

\subsection{Generation of GW Sources}\label{sec:gen_gw}

The generation of GW sources is performed using the specified models and model parameters in the following way.

\begin{enumerate}

    \item \textbf{Merger rate:} For the BBH merger rate redshift evolution, we have used the merger rate equation based on the empirical Madau-Dickinson star-formation rate \citep{Madau:2014bja} convoluted with the time-delay to form the black hole starting from the progenitor star. It is given by, 
    
    \begin{eqnarray*}
    \rm 
    R(z) = R_0 \frac{\int_z^\infty p(t_d|d, t_d^\text{min}, t_d^\text{max}) R_\text{SFR}(z_f) \frac{dt}{dz_f}dz_f}{\int_0^\infty p(t_d|d, t_d^\text{min}, t_d^\text{max}) R_\text{SFR}(z_f) \frac{dt}{dz_f}dz_f} \hspace{0.2cm},
    \end{eqnarray*}

    where, $z_f$ is the formation redshift, $p(t_d|d, t_d^\text{min}, t_d^\text{max})$ is the delay-time distribution with power-law index $d$ and minimum and maximum time-delay of $\rm t_d^\text{min}$ and $\rm t_d^\text{max}$. The time delay distribution is defined as 
    \begin{align}
        p_t(t_d|d, t_d^\text{min}, t_d^\text{max}) \propto \begin{cases}
            (t_d)^{-d} & \quad t_d^\text{min} < t_d < t_d^\text{max} \\
            0 & \quad \text{otherwise}.
        \end{cases},
    \end{align}
    where time delay is given by $t_d=t(z_m)-t(z_f)$; $t(z)$ being the age of the universe at redshift $z$, $z_f$ and $z_m$ being the redshifts of formation and merger respectively. We use the Madau-Dickinson model \citep{Madau:2014bja}
    \begin{align}
        R_\text{SFR}(z) = 0.015\frac{(1+z)^{m_{\alpha}}}{1 + \left( \frac{1+z}{1+ z_p} \right)^{m_\alpha + m_\beta}} \; M_{\odot} \text{Mpc}^{-3}\text{yr}^{-1},
    \end{align}
    for cosmic star formation rate evolution across redshift. In the equation \ref{eq:rate}, $\frac{dV_c}{dz}$ is the differential comoving volume at a redshift z. This is obtained from the cosmological model and the parameters mentioned above.

    \item \textbf{Mass distribution:} In equation \ref{eq:rate}, the source property distribution is incorporated within $p(\vec{\theta})$. For the masses of the GW source, A power-law + Gaussian model of the primary mass (heavier black hole in the BBH). Given a primary mass, a power-law model decides the secondary mass (lighter black hole in the BBH). $$
    \begin{array}{l} p\left(m_1 \mid M_{\min }, M_{\max }, \alpha, \mu, \sigma, \lambda, \delta \right) \propto S\left(m_1 \mid M_{\min }, \delta \right) \times \vspace{0.3cm}\\ \left\{\begin{array}{ll}\left(1-\lambda\right) P\left(m_1 \mid M_{\max }, M_{\min }, \alpha\right)  +\lambda G\left(m_1 \mid \mu, \sigma\right) & {\rm for \hspace{0.2cm}} M_{\min }<m_1<M_{\max }, \vspace{0.4cm}\\ 0 & \text {otherwise. }\end{array}\right.\end{array}
    $$
    Here $P(m_1 \mid M_{\max }, M_{\min }, \alpha)$
    is the truncated power law distribution and $G\left(m_1 \mid \mu, \sigma\right)$ is a Gaussian distribution with a mean $\mu$ and standard deviation $\sigma$. The distributions are given by, 
    
    $$
    P\left(m_1 \mid M_{min}, M_{max}, \alpha \right) \propto \left\{\begin{array}{ll}
    m_1^{-\alpha} & M_{\min }<m_1<M_{\max }, \\
    0 & \text { otherwise. }
    \end{array}
    \right.
    $$
    and,
    $$
    G\left(m_1 \mid \mu, \sigma\right)=\frac{1}{\sigma \sqrt{2 \pi}} \exp \left(-\frac{\left(m_1-\mu\right)^2}{2 \sigma^2}\right).
    $$
    Here $S(m_1 \mid M_{min}, \delta)$ is a smoothing function given by,
    $$
    S\left(m_1 \mid M_{\min }, \delta\right)=\left\{\begin{array}{ll}
    0 & m_1<M_{\min }, \\
    f(m_1-M_{min}, \delta) & M_{\min }<m_1<M_{\min }+\delta, \\
    1 & m_1>M_{min}+\delta.
    \end{array}
    \right.
    $$
    The function $f(m, \delta)$ is defined as follows,
    $$
    f(m, \delta)= \left(1+ e^{\left(\frac{\delta}{m} + \frac{\delta}{m-\delta} \right)} \right)^{-1} .
    $$
    The secondary mass is sampled from a power-law model given by, 
    $$
    P\left(m_2 \mid M_{min}, m_1, \beta \right) \propto \left\{\begin{array}{ll}
    m_2^{\beta} & M_{\min }<m_2 \leq m_1 \\
    0 & \text { otherwise }
    \end{array}
    \right.
    $$
    
    \item \textbf{Spin magnitudes and orientations:} The magnitude of the BBH spins are chosen with the help of effective spin parameter $\chi_{\rm eff}= \frac{m_1 \chi_{1z}+ m_2 \chi_{2z}}{m_1 +m_2}$. Here, $z$ is the direction of the angular momentum vector. Therefore, the effective spin $\chi_{ \rm eff}$ tells us the sum of the mass-weighted aligned spins of the binary black hole. The value of $\chi_{\rm eff}$ is chosen from the uniform distribution given by,
    $$
    P\left(\chi_{\text {eff }}\right) \propto \mathcal{U}[-1,1],
    $$
    with spin orientations of the black holes ($\theta_1$ and $\theta_2$) are random with respect to the direction of the orbital angular momentum.
    $$
    P\left(\cos\theta_1), P(\cos\theta_2\right) \propto \mathcal{U}[-1,1],
    $$

\end{enumerate}

The generation of these sources is done using the Python module \texttt{GWSim} \citep{Karathanasis:2022hrb}. The choice of the models and the values of the model parameters is summarized in the table \ref{tab:bbh_params_models}.

\subsection{Simulating Gravitational Lenses}

%\textbf{Generation of galaxy lenses from numerical simulation} From the observation-drive Schechter function \cite{1976ApJ...203..297S, 2016MNRAS.459.2150W}, we obtain the galaxy lenses. We choose the values of the Schechter parameters from the work by D. J. McLeod et al. \citep{McLeod_2021}, compiling various galaxy surveys and finding the intrinsic galaxy stellar mass function (GSMF). The analysis finds the fitting parameters of the GSMF to be non-evolving across the redshift range of $\rm z=0.25$ to $\rm z=3$. We choose the values of the parameters $\rm logM_\star, log\phi, \alpha =  10.96, -2.99, -1.37$ found for sources up to a redshift of $z=0.5$. respectively to integrate over the mass range of $\rm 10^8 - 10^{12}M_{\odot}$ and calculate the number density of lenses per unit comoving volume. We find the number density of the galaxies to be $\rm n_{gal}= 1.08 \times 10^{-2} Mpc^{-3}$. Then, up to a redshift of $ \rm z_{max}=1.4$, we find the total comoving volume, which essentially allows us to find the mean number of galaxies within that volume. We call the masses from the Schechter function, redshifts from the uniform in comoving volume, and Right Ascension (R.A.) and Declination (Dec.) uniformly across the sky. Taking galaxies from the Poissonian distribution with mean $\rm n_{gal} \times V_{comoving}(z=1.4)$, we find about 445 million galaxies, used in our lensing simulation.

Gravitational lenses are sourced from the simulated galaxy catalog MICECAT v2.0 \citep{Crocce:2013vda}. MICECAT v2.0 is a synthetic simulated galaxy and dark matter halo catalog derived from the Marenostrum Institut de Ciéncies de l'Espai Grand Challenge (MICE-GC) N-body cosmological simulation. It provides a realistic mock catalog of approximately 500 million galaxies, including their positions, redshifts, magnitudes, shapes, stellar masses, metallicities, and star formation rates, enabling studies of galaxy evolution, clustering, and large-scale cosmic structure. The stellar masses of the galaxies lie in the range $ \rm 10^{6.5} - 10^{12.3} M_{\odot}$. The galaxies in the catalog are spread across one octant of the sky, spanning the R.A. $ \in [0, \pi/2]$ and Dec. $ \in [0, \pi/2]$, up to a maximum redshift of $ \rm z_{\rm max} =  1.4$. We use these 500 million galaxies: their stellar masses and their 3D positions (R.A., Dec. and redshift) as lenses for our lensing simulation. Now, in addition, to incorporate the effect of the dark matter halo in lensing, we use the empirical velocity dispersion relation, the Faber-Jackson relation \citep{1976ApJ...204..668F}, given by,

\begin{equation}
    \rm \sigma_v = \sigma_{v0} \left( \frac{M_{*}}{M_{*0}} \right)^{\gamma} \hspace{0.2cm},
\end{equation}
here, we chose the fiducial values: $\rm \sigma_{v0} = 200 km/s$, $\rm M_{*0} = 10^{11} M_{\odot}$ and $\rm \gamma = 0.25 $ \citep{Auger_2010}.

We create a singular isothermal sphere (SIS) profile of mass distribution for lenses, which is used as an approximate lens profile for dark matter haloes here \citep{1977ApJ...214..488S}.
Its mass distribution is characterized by one parameter: the velocity dispersion $\sigma_v$, because $\rho(r) = \frac{\sigma_v^2}{2\pi G r^2}$. The velocity dispersion is obtained for a galaxy from the Faber-Jackson relation, mentioned above. 

To mention a few caveat of the SIS model is that: (i) it is spherically symmetric density profile, therefore, it misses effects of angular momentum of the matter (ii) it predicts infinite mass-density at small radius scales, i.e., as $r \rightarrow 0$, $\rho \rightarrow \infty$, (iii) the mass enclosed by an SIS lens is effectively undefined, i.e., $M(R) = \int_0^R \rho(r) 4\pi r^2 dr \propto \int_0^R \frac{1}{r^2} 4\pi r^2 dr \propto R \rightarrow \infty$ as $R\rightarrow \infty$. However, it provides a simple understanding of how the flat rotation curve of galaxies ($\frac{mv^2}{R} = \frac{GM(R)}{R}$) and their lensing effects. The SIS profile is well applicable for cold and collision-less matter in thermal equilibrium. Thus, in this work, we have considered the SIS model for lensing.

\begin{figure}
    \centering
    \includegraphics[width=0.8\linewidth]{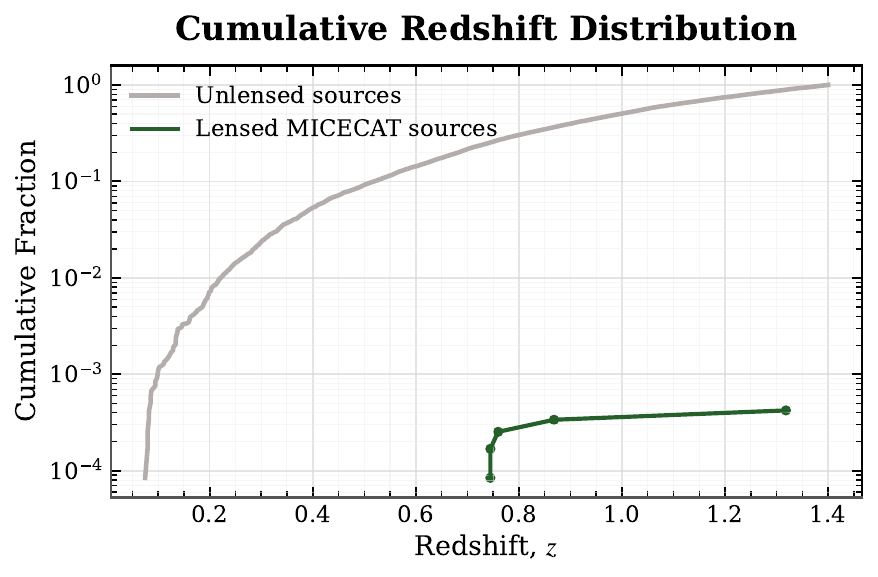}
    \caption{In this figure, we show the optical depth of GW sources lensed through the MICECAT catalog. The gray solid line shows the fractional number of unlensed GW sources (detected + undetected). The green lines shows the fraction of unlensed events that are getting lensed for the MICECAT catalog, respectively. Both these curves tend to $ 4-5 \times 10^{-4}$ as the redshift approaches the end of the simulation at $\rm z_{max}=1.4$, with dots along the curve representing the source redshifts of the lensed GW sources. To make the comparison even, the unlensed sources are also taken from the same octant of the MICECAT sky.}
    \label{fig:op_depth}
\end{figure}

\subsection{Performing Gravitational Lensing of GW Sources}

With the GW sources and SIS lenses, we can now simulate the lensing of these GW sources. We begin by defining the characteristic lensing angular scale around an SIS halo is known as the Einstein angle. It is given by,

\begin{equation}
    \rm \theta_E = 4\pi \frac{\sigma_v ^2}{c^2} \frac{D_{ls}}{D_{s}} \hspace{0.2cm}.
\end{equation} 

Every halo, thus, can do lensing of the background objects. However the effects vary depending on the impact parameter of the source from the centre of the lens. We consider a cone with the central axis, along the line-of-sight joining the observer and the lens, with a half-angle equal to the Einstein angle. Any object sitting in the background of the lens, and inside this cone, is strongly lensed and produces two images: one magnified and one demagnified \footnote{Any source falling outside this angular scale is weakly lensed, and it does not produce multiple images. Such sources are not considered in this work.} \citep{1992grle.book.....S}. The magnifications, time delays, and phase shifts of the image GWs are given by,

\begin{eqnarray}
    \rm 
    \mu_{\pm} = \pm 1 +\frac{1}{y}, \\
    \Delta t_d = \frac{8GM_{lz}y}{c^3}, \\
    \phi_{+} = 0 \text{ and, } \phi_{-} = -\frac{\pi}{2},
\end{eqnarray}

We apply this set of modifications for the lensing of the GW sources. The distances of the images of the lensed GW sources are modified by the magnification factor as follows $\rm d_{l, \pm} = \frac{d_{l, true}}{\sqrt{\mu_{\pm}}}$. The time-delay and the constant phase shift are applied to the magnified and demagnified GW images by the aforesaid amount. In the next subsection, we discuss the properties of the lensed sources and their visibility in terms of matched-filter searches.

In the figure \ref{fig:op_depth}, we show the cumulative fraction of lensed and unlensed GW sources. We use the sources within the same octant of the sky as the MICECAT catalog, up to a max redshift of 1.4, which leads to a total of 11,840 GW events. Out of these sources, we find 5 of them are lensed by MICECAT lenses. Both curves are scaled by the total GW sources. Thus we obtain a fraction of $5/11840=4.2\times 10^{-4}$, at $z \approx 1.4$. We can calculate the lensing probability of GW sources using this fraction as follows: $\rm \frac{N_{lensed }}{N_{all}} = 1 - e^{- \tau} \approx \tau$, when $\tau$ is small as compared to unity. Thus we can calculate the probability for lensing as $\tau \approx 4.2 \times 10^{-4} = 0.042\%$, which is a smaller quantity than the $1\%$ estimate of the lensing optical depth. 
%We account the difference on the realistic nature of the MICECAT simulation: it uses spatial clustering of galaxies, their redshift, mass and number density information for lensing. 
We account the difference between the theoretical $1\%$ estimate and the observed $0.042\%$ on the non-uniformity of the sources across the sky. All 11840 GW sources, coming randomly from a Poissonian distribution of R.A. and Dec., are spread across one octant of the sky, roughly $\approx$ 5,156 $\rm{deg}^2$. As a consequence, these sources do not cover the octant uniformly and do not constitute a continuous field. The process of a source to lie behind a lens is stochastic in nature. This stochasticity  is reflected here, which reduces the lensing probability lower. 

In the following section \ref{sec:results}, we first describe the selection of unlensed and lensed GW events through a matched-filter search. We then discuss the methodology applied to search for lensing. We then find out the lensing false alarms from the population of CBC sources and the detectability condition for a lensed GW.

\begin{table}
\label{tab:lensed_events}
\begin{tabular}{rrrrrrrrr}
\toprule
$m_1 (M_\odot)$ & $m_2 (M_\odot)$ & $d_L (Mpc)$ & $z$ & $t_d (days)$ & $\mu_+$ & $\mu_-$ & $\mathrm{SNR}_1$ & $\mathrm{SNR}_2$ \\
\midrule
7.621 & 7.143 & 9299.891 & 1.318 & 68.209 & 2.388 & 0.388 & 11.044 & 4.788 \\
16.418 & 7.280 & 4595.634 & 0.745 & 1.211 & 2.849 & 0.849 & 5.975 & 3.590 \\
6.130 & 6.059 & 4595.634 & 0.745 & 1.211 & 2.849 & 0.849 & 10.995 & 3.839 \\
30.780 & 15.011 & 4709.792 & 0.760 & 16.596 & 3.049 & 1.049 & 15.697 & 8.734 \\
15.677 & 15.289 & 5549.773 & 0.868 & 12.411 & 3.190 & 1.190 & 7.774 & 4.202 \\
\bottomrule
\end{tabular}
\caption{Source properties (masses and distances), lensing effects (magnification and time-delay) and network matched-filter signal-to-noise ratios of lensed events.}
\end{table}

\section{Results} \label{sec:results}

We use an upgraded (O5) detector network of five detectors: H1, L1, V1, A1, and K1 for the detection of GW events for an observation period of 10 years with $0.75$ duty cycle. The sensitivities of the upgraded detector network are discussed in the following work \citep{noise_o5}.

To detect the presence of GW signals from the raw strain data, we calculate the noise-weighted overlap of the strain with the template GW waveform. This is known as the matched-filter search \citep{Allen:2005fk, Sathyaprakash:2009xs, Babak:2012zx} The matched-filter SNR is given by,

\begin{equation}
    \rho = \frac{|\langle \tilde{h}(f) | \tilde{d}(f) \rangle |}{\sqrt{\langle \tilde{h}(f) | \tilde{h}(f) \rangle}}\hspace{0.2cm},
\end{equation}

where the inner products are defined as follows,

\begin{equation}
    \langle \tilde{a}(f) | \tilde{b}(f) \rangle = 4 \rm {Re}\left[ \int_{f_{min}}^{f_{max}} \frac{\tilde{a^*}(f) \tilde{b}(f)}{S_n(f)}  \right] \hspace{0.2cm},
\end{equation}
where, $\rho$ is the matched-filter SNR and $f_{\rm min}= 20$ Hz is considered in the analysis. Here, $\tilde{h}(f)$ is the template strain of GW and $\tilde{d}(f)$ is the data, both in the frequency domain. $S_n(f)$ is the noise power spectral density. This matched-filter search finds the GW signals from the strain data. The higher the matched-filter SNR, the higher the information content of the GW signal in the data. Given a network of N detectors, the matched-filter SNR across the detector network is defined as, $\rho_N = \sqrt{\Sigma_{i=1}^N \rho_i^2}$, where $\rho_i$ is the matched-filter SNR at the individual detector.  For the selection of super-threshold events, we pick up events with an individual SNR of 10 in at least 3 detectors.

\subsection{Selection of lensed and unlensed GW sources through matched-filter search}

In our simulation of lensing, we find five pair of lensed GW counterparts. In the table \ref{tab:lensed_events}, we discuss the source properties, lensing characteristics and matched-filter detectability of the lensed signals. In the first four columns, we show the primary mass, secondary mass, luminosity distance and redshift of the lensed GW sources. In the next three columns, we put the lensing effects, i.e., time-delay and magnifications of the lensed events. In the final two columns, we have mentioned the network matched-filter SNR of the magnified and the demagnified image. Note that, for the lensed GW signals, the maximum SNR obtained is 15.69. However, as this is a five-detector combined SNR, individual detector SNRs can still be low. Here, for the event mentioned above, the individual detector SNRs are 7.05 (H1), 10.46(L1), 6.44(V1), 0.87(K1), 6.69(A1). Its demagnified counterpart is recovered at the network matched-filter SNR of 8.73.

We find that, no lensed GW event pair (i.e., both the lensed images) is recovered at a high SNR even with the next generation of GW sources. This is primarily because the lensed sources, while being within the the detectors' reach, do not have have the required source properties to be detected through matched-filter searches. More massive lensed sources have potentially higher chance of being detected at those redshifts, but such sources will be scarce as the population of GW sources do not allow the high abundance of heavy sources. However, note that the matched-filter search for lensed events is not related to the discovery of the lensed events. Their detection discussion is followed in the subsection \ref{subsec:sel}. 

%We find that no lensed event passes the threshold criteria, let alone be both magnified and demagnified counterparts. However, as can be observed from the table \ref{table:lensed_events}, we have the highest SNR of 15.69 and 8.73 from the counterparts of a lensed GW signal.

\begin{figure}
    \centering
    \includegraphics[width=0.8\linewidth]{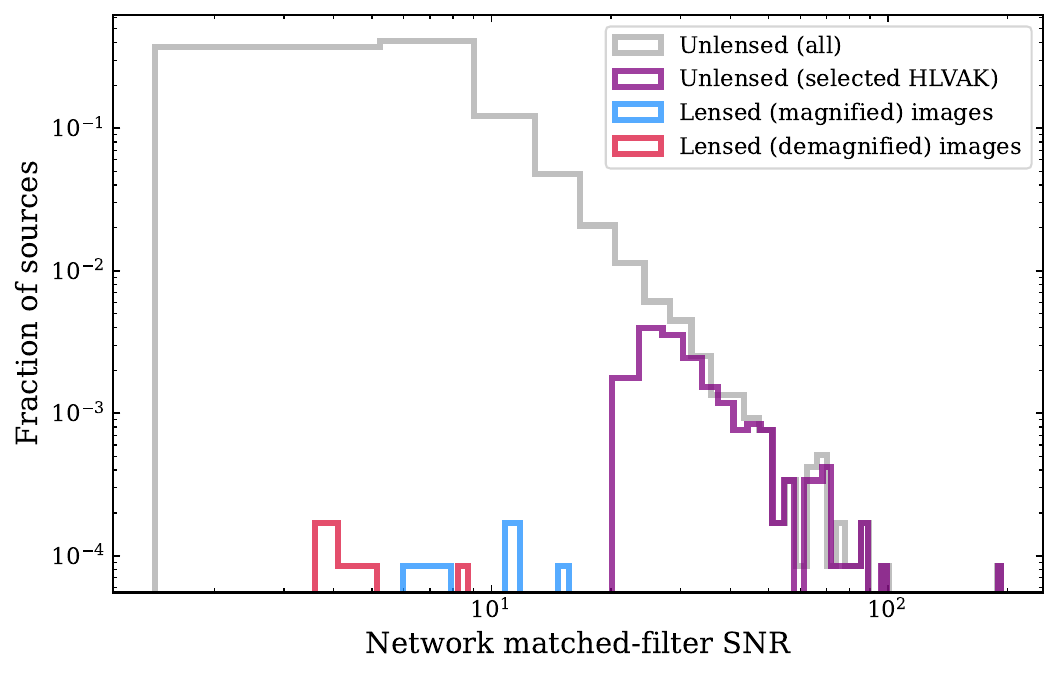}
    \caption{In this figure, we show the distribution of network matched-filter SNR of the unlensed and lensed GW sources. For the selection of GW events, we pick events with three detector individual SNR of or above 10. We observe that the highest SNR of the unlensed GW events reached with O5 detectors is around 200. On the other side, the lensed events are distributed in the lower ends of the SNRs, with the highest-SNR event reaching a network SNR of 15.697 and its demagnified counterpart is at an SNR of 8.73. All other lensed events have lower SNRs for both the magnified and the demagnifed images.}
    \label{fig:snr_dist}
\end{figure}

For the unlensed event searches, we find a total of 226 unlensed events pass the selection condition lying in the octant of the MICECAT galaxies. For the GW events: (i) all unlensed, (ii) selected unlensed, and (iii) all lensed GW sources, we show the distribution of the network matched-filter SNR in the figure \ref{fig:snr_dist}. We also show the distribution of the SNRs of the selected GW events in the same panel. Three detector individual SNR above 10, sets a network of around $10\sqrt{3} \approx 17.32$, which is close to the value \footnote{We say ``close" and not ``exact" because the other two detectors where the signal is observed with low SNRs also contribute.} where the unlensed selected sources have started showing up in the SNR distribution. The addition of detectors contributes to the network matched-filter SNR and thus the detectability of the GWs.

\begin{figure}
    \centering
    \includegraphics[width=\linewidth]{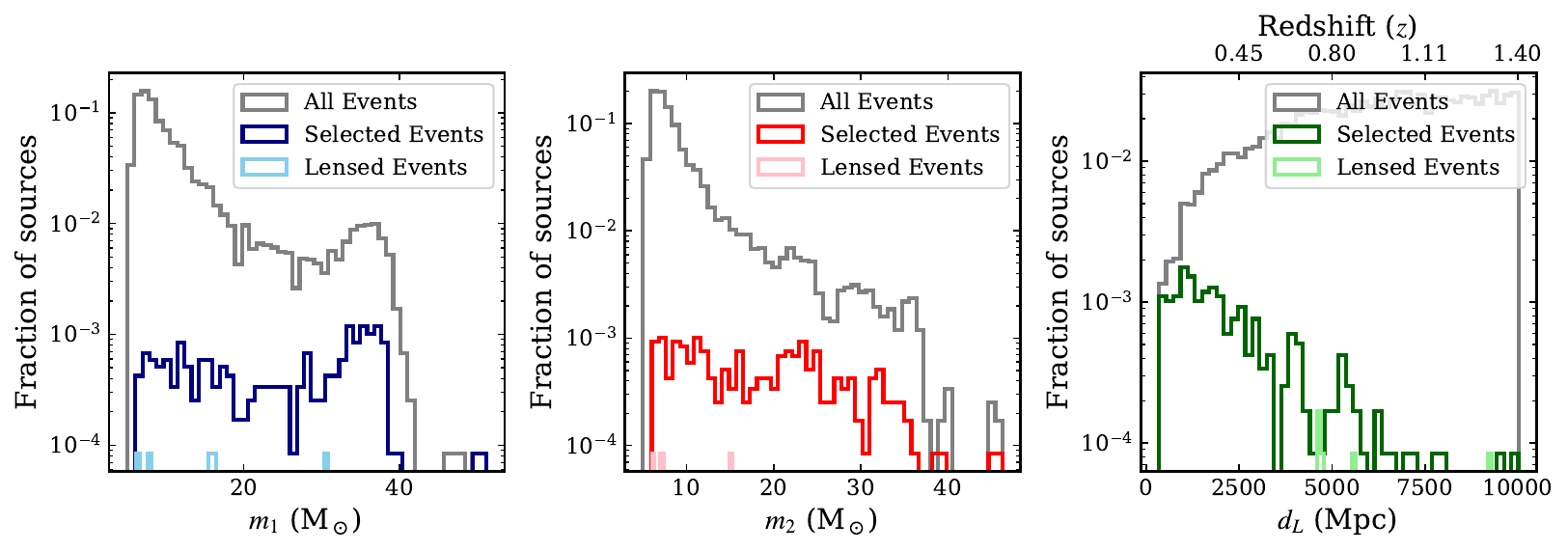}
    \caption{In this figure, we show the distribution of the source parameters of the unlensed all events, unlensed selected events, and lensed all events. In particular, we show the distributions of the primary mass (left panel), secondary mass (middle panel), luminosity distance and redshift (right) panel.}
    \label{fig:all_event_details}
\end{figure}

In the figure \ref{fig:all_event_details}, we show the distribution of the source parameters in the of these events. In the left, middle, and right panels, we show the  primary mass distribution, secondary mass distribution (both primary and the secondary masses are in the source frame), luminosity distance distribution of these sources respectively. For the unlensed selected events, we observe a bump in the primary masses near $35 M_{\odot}$. We can also spot a similar feature in the secondary mass distribution around $25 M_{\odot}$, because the secondary mass distribution is skewed towards the primary mass achieving a near unity mass ratio. We observe that sources are present above $50 M_{\odot}$, as such sources are suppressed due to the pair-instability supernova \citep{Woosley:2021xba}. However, dynamical formation channels such as hierarchical merger of BBHs can populate those masses\citep{n6p4-ftgq}. We also note that, at higher distances or redshifts, these detected unlensed sources fall off rapidly. Now for the lensed sources, we cannot conclude about their mass distribution as very few sources are selected. However, we can state that, the primary masses are in the range of $6-31 M_{\odot}$ and the secondary masses are within the range of $6-16 M_{\odot}$. However, we note that, these sources have redshifts of $0.7$ and above. Again, such low count does not provide an idea of the distribution. However, lensed sources coming from high redshifts agree with the fact that, far away sources have a higher probability of getting lensed because more structure is present between the source and the observer.

To summarize, we find 0 out of 5 lensed GW event is selected through our selection conditions. Their matched-filter SNRs are on the lower-end of the distribution. On the other hand, 226 out of 11840 unlensed events are selected. Note that the effective sky coverage is 1/8th of the full sky and the redshift limit is $\rm z_{max}=1.4$, whereas GW detectors have a full-sky coverage for detection of sources and in the O5 run, their sensitivity is expected to reach beyond the redshift of $\rm z_{max}=1.4$ for certain high-mass sources, as observable in the figure \ref{fig:all_event_details}.

In the next section \ref{subsec:sel}, we discuss how we apply a set of physically motivated conditions for the detection of GW lensing. We state the four selection stages, passing through which we classify an event pair as a lensing candidate.

\subsection{Identification of noise false alarms in lensing detection}\label{subsec:sel}

\begin{figure}
    \centering
    \includegraphics[width=0.8\linewidth]{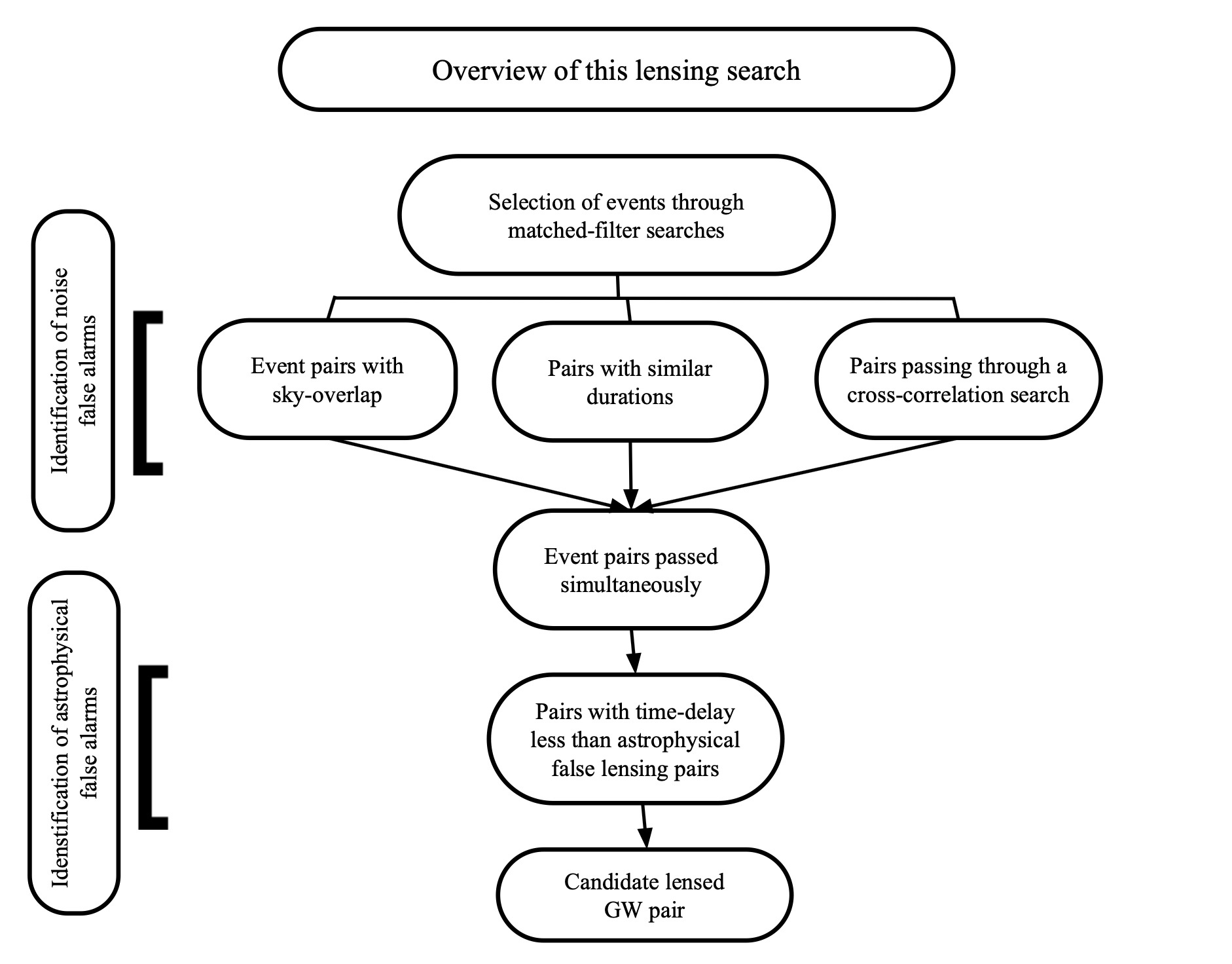}
    \caption{In this figure, we show the schematic diagram for the detection of lensed GW signals. The first step is the selection of GW events through a matched-filter based search. On those selected GW events, we perform a set of three checks to remove the false alarms from noise. The event pairs passing through these three checks can contain astrophysical false lensing alarms. To remove those, we use the information of the arrival time difference. An event pair are classified as candidate lensed event pairs, if it passes through the noise false alarm identification tests as well as the astrophysical false alarm identification test.}
    \label{fig:lensing_selection}
\end{figure}

The detection of a lensed GW pair through \texttt{GLANCE} is subjected to the conditions mentioned below, when all of these are satisfied simultaneously. We check the sky-overlap of the event-pair, and classify the overlapping pairs as interesting, since lensed GW signals will have overlapping sky-localizations with the GW detectors with O5 sensitivity. We also check the similarity of the in-band durations of the best-fit matched-filter template because the lensed GWs will share identical signal evolution morphology. We perform cross-correlation of the strains of the event pairs passing through both these conditions. We estimate the region in the time-delay vs cross-correlation SNR plane where a detection can be made with certainty. Event pairs which fall in the region are classified as lensed candidate. These conditions are discussed in details below and summarised in the schematic diagram \ref{fig:lensing_selection}. We have two level of tests to remove the false lensing alarms. This subsection deals with identification of false alarms from noise. The next subsection deals with the identification of the false lensing alarms from the astrophysical population of GW sources.

\begin{figure}
    \centering
    \includegraphics[width=0.75\linewidth]{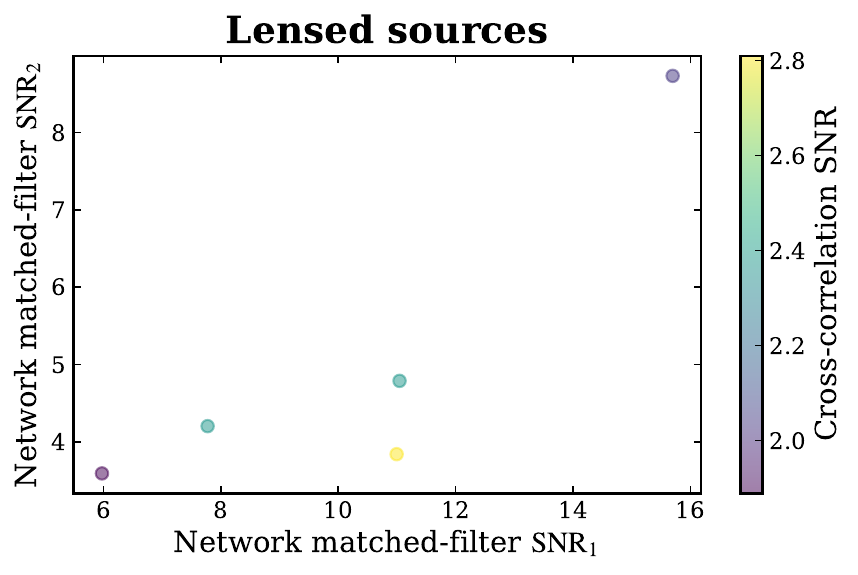}
    \caption{In this figure, we show the cross-correlation SNR of the lensed event pairs (left panel) and of the unlensed selected event pairs (right panel) as a function of the network matched-filter SNR of the events in the pair.}
    \label{fig:lensed_snrs}
\end{figure}

\begin{enumerate}
    \item \textbf{Event pairs with sky-overlap:} Since lensed GW images are supposed to be separated by $\rm arcsec-arcmin$ angular scales in the sky. Therefore, with O5 sensitivity of IGWN detectors, where sky-localization error can be a few sq. degrees to tens of sq. degrees, lensed GW counterparts shares the same sky-localization. As a consequence, we search for lensing only for two GW events sharing the sky-localization error. This selection condition can be set at: overlap at 50\% credible region, overlap at 90\% credible region, etc. Here, we set the condition of overlap at 90\% credible region to pass a larger fraction of unlensed GW events. 
    
    Therefore, to find the sky-overlapping event pairs, we use the methodology as follows. We estimate the sky-localization (R.A. and Dec.) and coalescence time ($t_c$) of the 226 super-threshold candidates using \texttt{BILBY}. Taking the posterior samples of R.A. and Dec., we perform this probability density estimation on the sky-coordinate pixels using \texttt{HEALPY} with NSIDE = 512, providing $\approx$6.87 arcminutes of resolution across the sky. We find the highest-probability pixels adding up to a cumulative probability of 0.9. This provides us with the pixels contributing to 90\% credible region of the sky-localization of the GW event. If two events have one or more common pixels between their 90\% credible region, we call these two events a sky-overlapping event pair.

    \item \textbf{Pairs with similar duration:} Since strong lensing in the geometric optics regime does not change the morphology of the GW signals, if matched-filter searches pick two events in two different regimes in the parameter space such that their signal durations are apart by some margin, they cannot be lensed counterparts. Thus, for lensing searches, we consider GW signals with similar durations of the template used for the best-fit matched-filter search. Depending on the parameter estimation of the GW source, we can decide up to what duration the in-band GW signal can reach, depending on the source parameter estimation uncertainty. Here, we choose a fractional error on the duration to be $\frac{d(\Delta t)}{\Delta t} = 25\%$, which corresponds to a chirp mass uncertainty of $\frac{d(\Delta \mathcal{M}_c)}{\Delta {M}_c} = 15\%$\footnote{This follows from the fact that, a circular binary with chirp-mass $\mathcal{M}_c$, spends the following amount of time in a frequency range [$\rm f_{min}, f_{max}$]: $\Delta t = \frac{5}{256} \left(\frac{G\mathcal{M}_c}{c^3} \right)^{-5/3} \frac{1}{\pi^{8/3}} \left(f_{min} ^{-8/3} - f_{max}^{-8/3}\right)$ .}, a reasonable approximation for low matched-filter SNR signals.

    For the sky-overlapping event pairs, we calculate the duration of the best-fit matched-filter template of the GW-signal using the \texttt{IMRPhenomD} \citep{2023ascl.soft07019P} waveform model. Assuming that the matched-filter search provides an approximate template \footnote{The 15-dimensional source parameter estimation is required to find the best-fit GW model.}, we consider an error-bar of $\pm 25\%$ on the estimation of the duration. We find 35 unlensed event-pairs satisfy the condition. Sky-overlapping events with overlapping duration are selected for the cross-correlation process to investigate further for lensing.

    \item \textbf{Pairs passing through a cross-correlation search:} We use the coherent phase information of the GWs to look for lensed GW counterparts. Since two lensed signals share similar strain characteristics and are supposed to overlap in phase, a cross-correlation search between the GWs can help us find the lensed signals. We select pairs that pass a certain cross-correlation SNR threshold. Here, we show the results for cross-correlation SNR thresholds of 2,3 and 5, respectively, with SNR of or above 2 being a very moderate detection and an SNR of or above 5 being a very robust one. We have shown the matched-filter SNRs of the events in the pair and the cross-correlation SNR in the figure \ref{fig:lensed_snrs}. Along the horizontal axis, we have the network matched-filter SNR of the magnified image and along the vertical axis, we show the network matched-filter SNR of the demagnified image. With the colour, we show the cross-correlation SNR of these event pairs. We observe that these event pairs produce a cross-correlation SNR between $2-3$. We find no observable correlation between the matched-filter SNRs and cross-correlation SNRs as these event pairs are not recovered with high matched-filter SNR. Thus, the cross-correlation SNRs are dominated by the noise of the detectors and no lensed event pair is detected at or above $3\sigma$ statistical significance from this simulation. However, in reality there will be a distribution of the lensing SNR due to Poissonian fluctuation of event rate and their astrophysical properties.

\end{enumerate}

To summarise, we find that 35 unlensed event pairs pass both the sky-overlap condition and duration overlap conditions. We perform cross-correlation on these event pairs and evaluate the cross-correlation SNR. We also performed the cross-correlation between the lensed images from the MICECAT catalog. The dependence of the cross-correlation SNR on the source properties of the event pair is shown in the figure \ref{fig:cc_snr_vs_prop}. The gray dots on the figure represent the unlensed event pairs, and the green triangles represent the MICECAT images. In the left panel, we put the cross-correlation SNR along the horizontal axis, and the chirp mass ratios of the events in the pair along the vertical axis. In the right panel, we put the cross-correlation SNR along the horizontal axis, and the ratio of the mass ratios of the events in the pair along the vertical axis. It is expected that as the chirp mass and the mass ratio of the two events are similar, i.e., $\mathcal{M}_1/\mathcal{M}_2 \approx 1$ and $q_1/q_2 \approx 1$, the event pair produces higher cross-correlation SNR \footnote{However, not only does the cross-correlation depends on the source property match but also it depends on the matched-filter SNR of the GW signal. This is because the matched-filter SNR describes how well the GW signal is recovered from the strain data.}. Lensed sources from both simulations combined are reaching up to a max cross-correlation SNR of $\approx$ 3, where the unlensed sources are reaching up to $\approx$ 5.

With such challenges associated with the detection of lensed GWs, we find that a higher count of available detectors can help the lensing detection in the following ways: (i) Availability of more detectors allow to constrain the GW signal in the data with the a better confidence. This is quantitatively captured by the matched-filter SNR of an event. As we discussed above, the combined information of the signal extractable from the data depends of matched-filter SNR across the detector network. This, in turn, depends on the available detector count for an observation. (ii) The arrival time of the signal at different detectors can provide a reduced sky-localization error. This helps a detection because the with overlapping source intrinsic parameters (e.g., masses and spins) but with non-overlapping sky-positions can be ruled out of lensing. (iii) The observation of an event pair at $N$ different detectors, allows a total of $^NC_2$ cross-correlation between the different combinations of the detector pairs. However, all of these was to find the similar GW sources both in intrinsic (masses and spins) and extrinsic (R.A., Dec) parameters and to suppress the uncorrelated noise. However, the astrophysical lensing contaminations are events which pass through all the lensing detection conditions mentioned above. Thus, the above treatment alone cannot remove the astrophysical contaminants. Lensed events and astrophysical contaminants can be segregated using the arrival-time information of the GW events. This is discussed in details in the following subsection \ref{sec:far}.

\subsection{Identification of astrophysical false alarms in lensing detection}\label{sec:far}

Two lensed GW counterparts have overlapping sky-localizations, similar in-band durations, and a high cross-correlation SNR. However, two events having overlapping sky-localizations, similar in-band durations, and a high cross-correlation SNR do not necessitate that the event pair is lensed. Unlensed astrophysical event pairs that qualify as lensed are known as lensing false alarms. To distinguish between whether two events are astrophysical false alarms or truly lensed signals, we deploy the following strategy. Astrophysical lensing false alarms can naturally arise from the population of unlensed GW sources given a certain characteristic timescale. If two events are farther apart in time than this characteristic timescale, the event pair is more likely to be unlensed. However, if the events  are appearing at a shorter time-delay than this characteristic timescale, the event pair can be a lensed pair. Thus, the events passing all three conditions mentioned before and having time delays shorter than the characteristic timescale are considered as lensing candidate events. We estimate this characteristic timescale as the minimum time-delay between the pair of events passing through the conditions listed in the previous subsection. Any shorter time-delay is significant for lensing, with longer delays getting plagued by astrophysical contaminants.

Such astrophysical false alarm event pairs pose a confusion to the detection of truly lensed GW events. Therefore, to discover a lensed GW signal, the identification of the parameter space region where the false alarms cannot affect the detection of a truly lensed event is essential.

% \begin{figure}
%     \centering
%     \includegraphics[width=0.8\linewidth]{figures/event_selection.pdf}
%     \caption{In this figure, we show the number of false lensing positives (top left), true lensing positives (top right), true lensing negatives (bottom left), and false lensing negatives (bottom right). We create the plots for threshold cross-correlation SNR ($\rm \rho_{th}$) of 2, 3, and 5, respectively. Circle points represent the unlensed events, stars represent lensed events from Non-MICECAT, and triangles represent lensed events from MICECAT.}
%     \label{fig:event_sel}
% \end{figure}

\begin{figure}
    \centering
    \includegraphics[width=\linewidth]{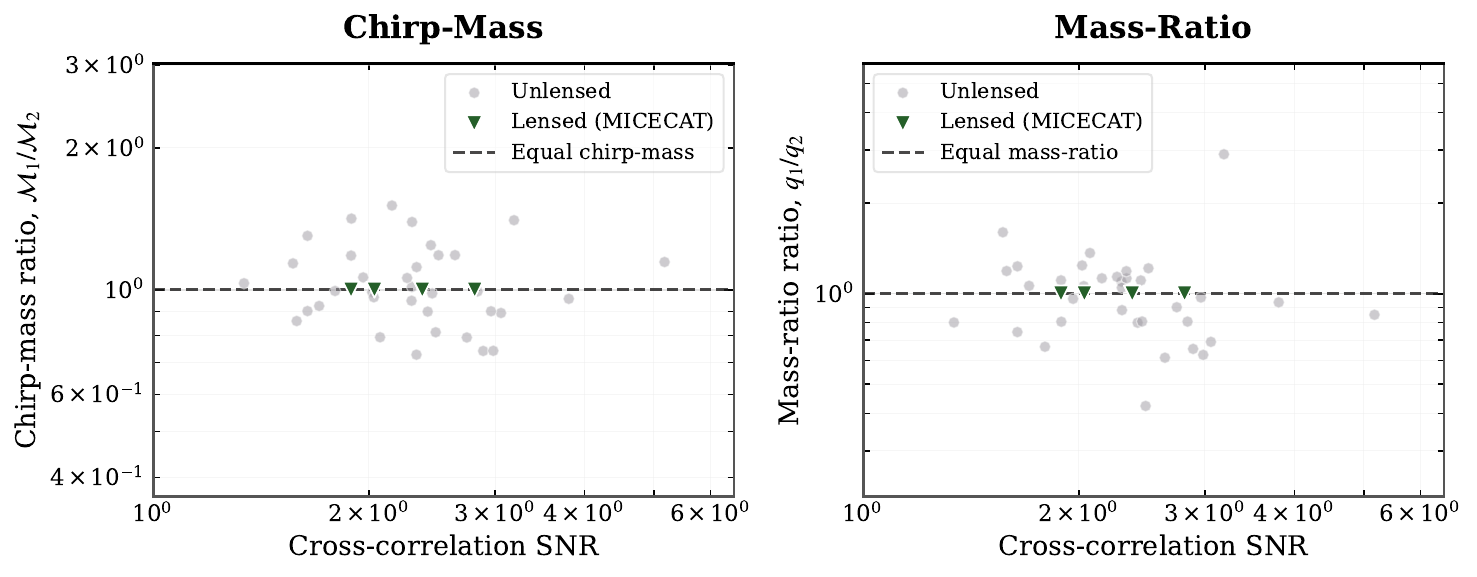}
    \caption{In this figure, we show the cross-correlation SNRs of the lensed and unlensed event pairs and the associated source properties of the two events in the pair. In the left panel, the cross-correlation SNR of an event pair is plotted along the horizontal axis and the ratio of their chirp masses along the vertical axis. In the right panel, the cross-correlation SNR of an event pair is plotted along the horizontal axis and the ratio of their mass-ratio along the vertical axis. The gray dots correspond to unlensed sources and the green triangles correspond to the MICECAT lensed events.}
    \label{fig:cc_snr_vs_prop}
\end{figure}

\begin{figure}
    \centering
    \includegraphics[width=\linewidth]{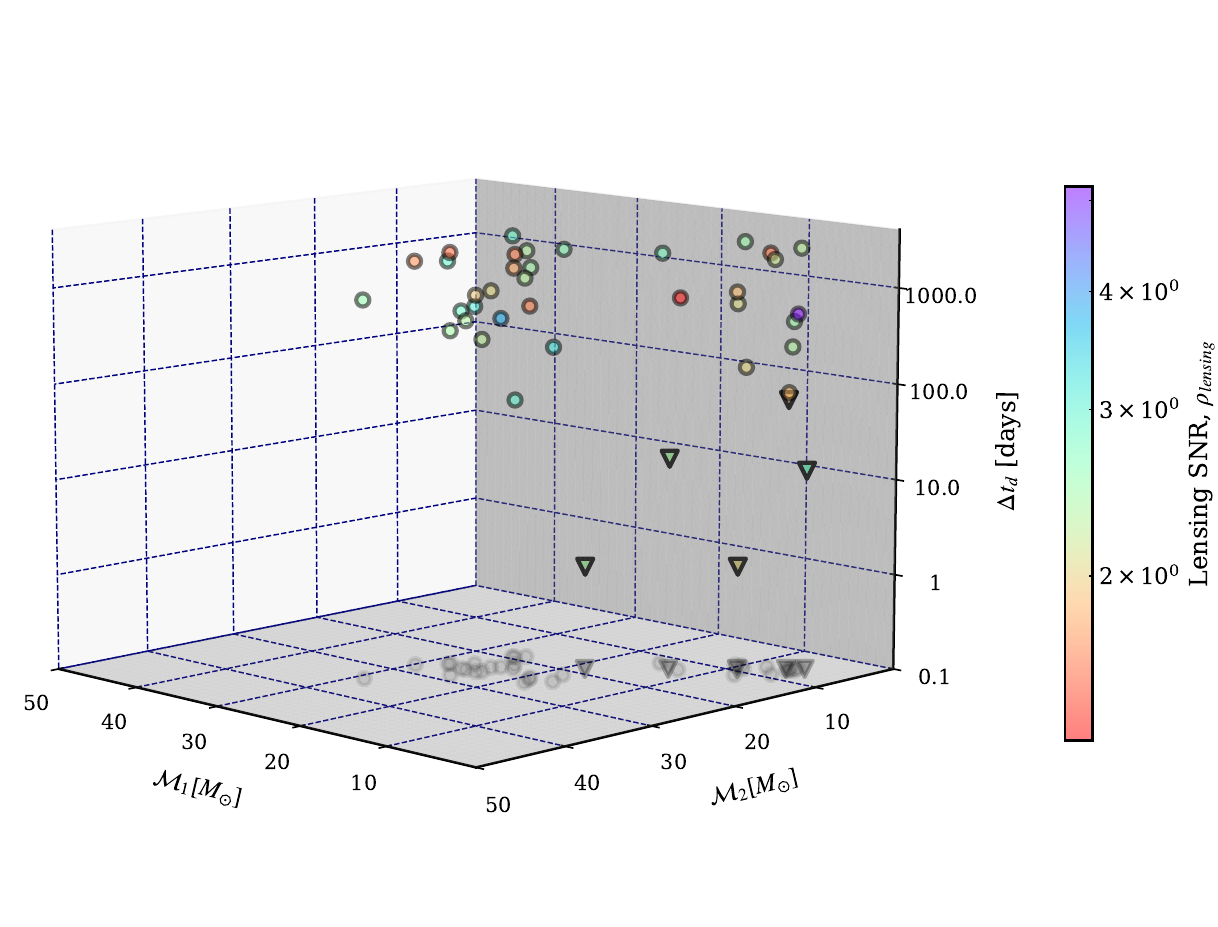}
    \caption{In this figure, we show the difference in the parameter space occupancy by the lensed and unlensed event pairs. We show the chirp masses of the event pair along the horizontal axes and the time-delay along the vertical axis. The unlensed event pairs are shown with circles and the lensed event pairs are shown with triangular points.}
    \label{fig:snr_vs_mc}
\end{figure}

In the left panel of the previous figure \ref{fig:cc_snr_vs_prop}, we showed the chirp masses (in terms of their ratios) of the event pairs and the cross-correlation SNR of the detection. Now, we plot the same with the addition of the time-delay information between the event pairs. In the figure \ref{fig:snr_vs_mc}, we show the distribution of the two chirp masses of the event pairs along the horizontal axes and their arrival time-difference along the vertical axis. Circles represent the unlensed pairs and triangles represent the lensed ones. The cross-correlation SNR of the event pairs is shown with the colors. From an observation of the distribution of the points along the vertical time-delay axes, we find that the lensed events are distributed mostly along the lower-time delays with their max time-delay of $ \approx 70$ days, whereas unlensed sources are more scattered towards the higher time-delays, with their max time-delay reaching $\approx 3000$ days. This indicates that the lensing false alarms, i.e., the unlensed events posing as lensed are not present in the smaller time-delays, when using only chirp masses (which is one of the best measured quantity from GW data) as a source parameter to compare between two events. We note that the lensed GW images fall under the sub-threshold category: with their cross-correlations SNRs lying in between 1 and 3 and time-delays within the range of 1-70 days. Similarly, there is a scatter of the unlensed events in cross-correlation SNR as well as in time-delay. Using these two independent informations, we can demonstrate that, there exists a region in the cross-correlation SNR vs time-delay plane where lensing mimickers do not dominant. This provides us an astrophysical contamination-free way to detect lensing. This is a key basis for a robust lensing detection, as discussed in the following section \ref{sec:detectability}. 

% In the figure, \ref{fig:event_sel}, we show how the cross-correlation alone can classify sources correctly. For a given threshold of the cross-correlation SNR, we can classify the sources into four distinct classes: False lensing positive = Detected for lensing but actually unlensed; True lensing positive =  Detected for lensing and actually lensed; True lensing negative = Not detected for lensing and actually unlensed; False lensing negative = Not detected for lensing and actually lensed. The three panels in the column show the number of sources that belong to these classes for the cross-correlation SNR threshold ($\rm \rho_{th}$) of 2, 3, and 5, respectively (top, middle, and bottom panels). We find that no lensed source pairs are above the threshold of 3; however, there are 44 unlensed source pairs above the criteria; notably, there are 3 sources above the threshold of 5 as well. However, we do not rely on cross-correlation SNR for the detection of lensed sources, as two unlensed astrophysical sources can mimic being lensed. To remove the astrophysical contamination for the detection of lensed sources, we impose the time-delay criteria on these pairs in the next section.

\begin{figure}
    \centering
    \includegraphics[width=0.8\linewidth]{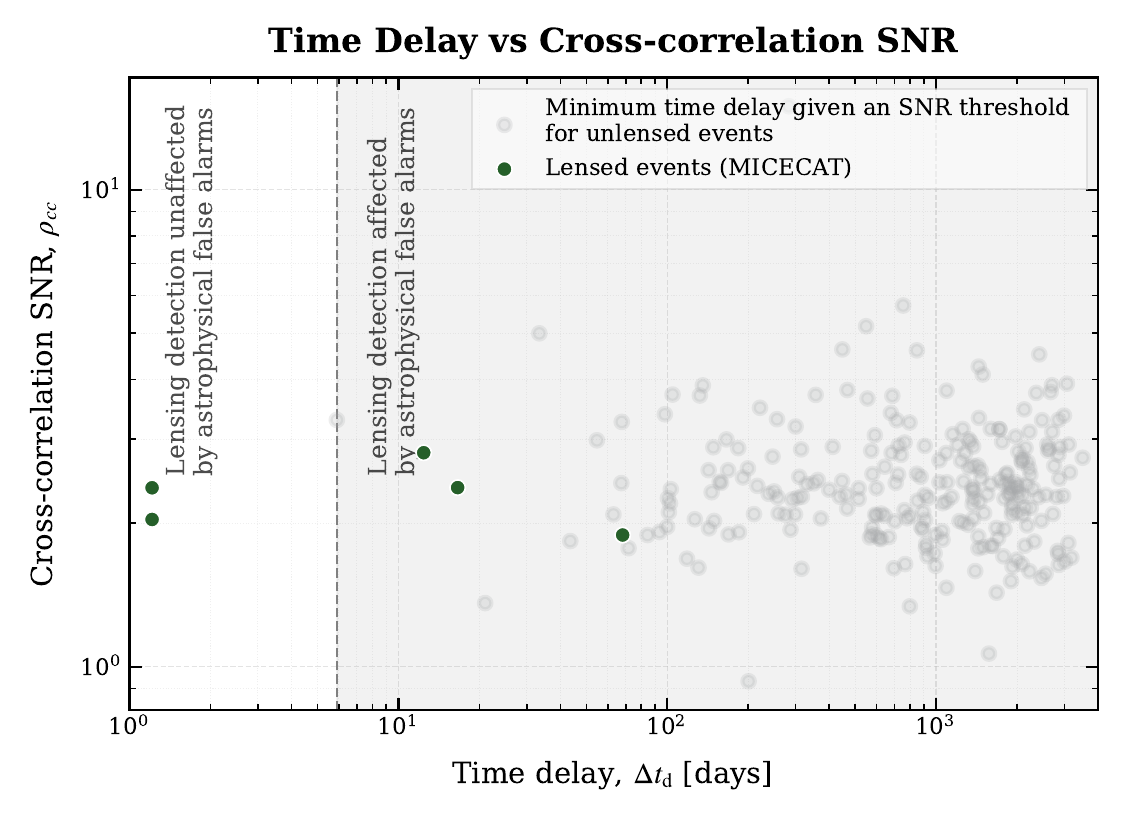}
    \caption{In this figure, we show the distribution of the event pairs in the time-delay vs cross-correlation SNR plane. Gray dots correspond to unlensed sources, and green triangles correspond to the MICECAT lensed events.}
    \label{fig:time_delay}
\end{figure}

\subsection{Condition on the Confident Detection of Lensed Sources}\label{sec:detectability}

The detection of lensed sources, while taking the astrophysical lensing false alarms into account, can be made by finding the distribution of the positions of unlensed events in the time-delay vs cross-correlation SNR plane. This has been shown in the figure \ref{fig:time_delay}. This plot can be divided into four regions: (i) Short time-delay, low cross-correlation SNR, (ii) Short time-delay, high cross-correlation SNR, (iii) Long time-delay, low cross-correlation SNR, (iv) Long time-delay, high cross-correlation SNR, where short-long and high-low can be set based on observational evidence. Out of these four regions, long-time-delay regions are plagued by astrophysical lensing contaminants: an unlensed event pair appearing as a lensed counterpart. However, in the short time-delay regime, a low cross-correlation SNR ($\leq 3$), hints at a weaker confidence of lensing detection, and a high cross-correlation SNR ($\geq 5$) makes an irrefutable claim of lensing.  

Here, in this figure, the first astrophysical contaminant appears in $\approx$ 6 days; therefore, two lensed events with time-delay less than 6 days will lead to a confident detection of GW lensing. We denote this timescale as the characteristic timescale for false lensing alarms. We find that no such super-threshold lensed GW event is positioned in that region with an O5 sensitivity of the detectors, with two sub-threshold lensed event pairs occupying the region.

The characteristic timescale with respect to which, we call other time-delays as shorter or longer, is the minimum time-delay from which the astrophysical contaminants start to plague the lensing detection. This timescale depends on the following quantities: (i) The rate of GW sources, which in turn depends on the merger rate of BBHs, (ii) The sky-localization error for a specific detector configuration, (iii) The matched-filter SNR threshold for the detection of GW sources. To describe the three points mentioned in details: firstly, the rate of GW sources tell us what is the expected time-delay between two unlensed events. Higher rate of GW events pushes the characteristic timescale to a lower value as more number of sources appear given a observation time window. Secondly, all GW sources do not overlap in the sky and depending on the sky-localization error of the event, we can find the expected time of overlap given two events randomly placed in the sky. This is greatly enhanced by the number of available detectors. We know that: (i) one detector: full sky sky-localization error, (ii) two detector: sky-localization error on a ring, and (iii) three detector: sky-localization error can come down to a single spot of certain area in the sky. This is how the sky-overlapping event-pair rate can depend on the number of available detectors. The number of available detectors, thus, pushes the characteristic timescale to a higher value. Also, a stringent sky-overlap condition, e.g., 50\% credible region overlap as compared to 90\% can push the characteristic timescale to a higher value, because fewer events occurring randomly across the sky, will pass the condition. Thirdly, depending on the selection function of individual GW sources, number of selected sources differs. More events will pass through a lenient selection function, whereas a stringent passing condition allow a smaller fraction of the events. Therefore, the selection condition can change the characteristic timescale, with stringent condition moving it to a larger value.

We can also make a GW source population dependent claim of lensing, by calculating the false alarm characteristic time-delay. Depending on the observed astrophysical population of GW sources, we can calculate the expected arrival time-difference between two similar sources. This arrival time-difference between two events depends on the source properties. As an example, from the observed BBH population, we can say that, mergers of BBHs with components $\approx 10 M_{\odot}$ happen more commonly than BBHs with components $\approx 100 M_{\odot}$. Therefore, the scale of arrival time difference two BBHs of $\approx 10 M_{\odot}$ is much shorter than the timescale for $\approx 100 M_{\odot}$. The observation of two BBHs with an arrival time-difference much shorter than its arrival time-difference scale thus points towards an astrophysically unlikely event pair and thus points towards lensing. This is a modelled approach to segregate lensed GW event pairs from astrophysically occurring false lensing event pairs. However, this can be done in a population assumption-free data-driven way, which is what we have performed here. We use the GW data of unlensed events and calculate the minimum time-required for two similar events (in the sky and in the in-band duration) and use that time-delay as a characteristic timescale. This is an integrated effect of all source properties and thus do not depend on the source population model chosen. Any event pair with time-delay shorter than the characteristic timescale is considered as lensed candidate event pair. On the hand, event pairs with time-delays larger than the characteristic timescale can either be lensed or unlensed - this region does not provide a promising detection of lensed GWs.

\section{Conclusion and Future Prospects} \label{sec:conclusion}

In this work, we perform the model-independent search for lensing using an upgraded GW detector network from a simulated data. We prepared a synthetic catalog of GW sources using \texttt{GWSIM} and sourced the galaxies from MICECAT for their lensing. We find that the fraction for GW sources to be lensed is $4.2 \times 10^{-4}$. However, these sources lie in the lower end of the matched-filter SNR searches, with the loudest lensed event pair detected with an SNR of 15.7 (magnified) and 8.7 (demagnified) respectively. The findings point that the feasibility of the detection of these strongly lensed GW pair is rare in the super-threshold regime, even with the upgraded detector network. The searches for lensed GWs in the super-threshold regime with an incorporation of sub-threshold events is thus the most optimistic way for the detection of lensed GW images \citep{PhysRevD.102.084031, Li:2019osa, Chakraborty:2026yci}. 

We discuss the challenges with the detection of the lensed GWs, associated with the detector noise, the number of available detectors, the astrophysical false lensing alarms. Through \texttt{GLANCE}, we have provided the method to solve the aforesaid challenges. For the detection of lensed sources, we imposed four conditions: (i) Event pair has a sky-overlap, (ii) Event pairs have the same in-band duration of GWs, (iii) Event pairs have a high cross-correlation SNR, (iv) Event pairs have a time-delay shorter than the astrophysical contaminants. These points guide us that sky-overlapping events that have similar durations, occurring within a span of 6 days, are the safest way to detect GW lensing, as within that time-delay astrophysical false lensing alarms did not occur once. Under the time-delay of 6 days, a high cross-correlation SNR $\geq 5$ would be a very robust detection. However, we find that the simulations we performed lead to a max cross-correlation SNR of $\approx$ 3. 

We note that, due to the availability of the MICECAT galaxies in one octant of the sky and up to a redshift of 1.4, our lensed sources are limited to that regime. However, GW detectors can observe sources anywhere across the sky, and highly magnified source lying beyond $z_{max} =1.4$ can also be observed, depending on the source properties and the magnification. Thus, the number of lensed events we quote here are conservative and the actual number of lensed events with an observation span of 10 years is at least eight-fold higher, due to incorporation of the full-sky events.

This work performs the end-to-end analysis of the detectability of lensed GW sources. Starting from the simulation of GW sources and galaxy lenses, we performed the lensing of the GW sources. We selected the events with a matched-filter search and searched for lensing using the model-independent framework \texttt{GLANCE}, with which we remove the false lensing alarms arising from noise as well astrophysical contaminants. We finally discuss the scope of the detection of lensed GW events and when such detections can be made confidently.

With the arrival of next generation of ground based GW detectors such as Einstein Telescope \citep{Punturo:2010zza} and Cosmic Explorer \citep{galaxies10040090}, detectable GW event rate will be detected than current observations, due to an order-of-magnitude improvement in the detector sensitivities \citep{ce}. The detectors, being able to probe high-redshifts, lensing is more likely to be detected as they have more intervening matter. These detectors will be able to probe merging BBHs through GWs up to a redshift of $z\approx 5$. However, the exact detectability conditions depend on the suppression of the noise false alarms and the characterization of the false lensing astrophysical event pairs, as done in this work for the O5 sensitivity of the detectors.

\section{Acknowledgements}

We thank Sudhir Gholap for carefully reviewing the manuscript during its internal review in the LVK collaboration. This work is part of the ⟨Data$|$Theory⟩ Universe Lab, which is supported by the Department of Atomic Energy, Government of India. We acknowledge the support of the Department of Atomic Energy, Government of India, under Project Identification No. RTI 4012. This research is supported by the Prime Minister Early Career Research Award, Anusandhan National Research Foundation, Government of India. The authors express gratitude to the computer cluster of \texttt{⟨data|theory⟩ Universe-Lab} for computing resources used in this analysis. We acknowledge the use of data from the MICE simulations, publicly available at \url{https://www.ice.cat/mice}. This work has made use of CosmoHub. CosmoHub has been developed by the Port d’Informació Científica (PIC), maintained through a collaboration of the Institut de Física d’Altes Energies (IFAE) and the Centro de Investigaciones Energéticas, Medioambientales y Tecnológicas (CIEMAT) and the Institute of Space Sciences (CSIC and IEEC), and was partially funded by the "Plan Estatal de Investigación Científica y Técnica y de Innovación" program of the Spanish government. 
We thank the LIGO-Virgo-KAGRA Collaboration for providing noise curves \citep{noise_o5}. LIGO, funded by the U.S. National Science Foundation (NSF), and Virgo, supported by the French CNRS, Italian INFN, and Dutch Nikhef, along with contributions from Polish and Hungarian institutes. The research leverages data and software from the Gravitational Wave Open Science Center, a service provided by LIGO Laboratory, the LIGO Scientific Collaboration, Virgo Collaboration, and KAGRA. Advanced LIGO's construction and operation receive support from STFC of the UK, Max-Planck Society (MPS), and the State of Niedersachsen/Germany, with additional backing from the Australian Research Council. Virgo, affiliated with the European Gravitational Observatory (EGO), secures funding through contributions from various European institutions. Meanwhile, KAGRA's construction and operation are funded by MEXT, JSPS, NRF, MSIT, AS, and MoST. This material is based upon work supported by NSF’s LIGO Laboratory which is a major facility fully funded by the National Science Foundation. We acknowledge the use of the following Python packages in this work: NUMPY \citep{harris2020array}, SCIPY \citep{2020SciPy-NMeth}, MATPLOTLIB \citep{Hunter:2007}, PYCBC \citep{alex_nitz_2024_10473621}, GWPY \citep{gwpy}, LALSUITE \citep{lalsuite}, BILBY \citep{Ashton_2019}, HEALPY \citep{Zonca2019} and GWSIM \citep{Karathanasis:2022hrb}.

\bibliography{sample701}{}
\bibliographystyle{aasjournalv7}

\end{document}